\documentclass[conference,10pt,letterpaper]{IEEEtran}

\usepackage[T1]{fontenc}
\usepackage{cite}
\usepackage{amsmath,amssymb,amsfonts}
\usepackage{graphicx}
\usepackage{subcaption}
\DeclareCaptionLabelSeparator{ieee}{.\nobreakspace\nobreakspace}
\usepackage{tikz,pifont}
\usepackage{algorithm}
\usepackage{algpseudocode}
\usetikzlibrary{arrows.meta,calc,backgrounds}\usepackage{pgfplots}\pgfplotsset{compat=1.18}
\usepackage{booktabs}
\usepackage{multirow}
\usepackage{url}
\usepackage[hidelinks]{hyperref}

\newcommand{\GradusAuthorNames}{Nanbing Li, Yansong Xu, and Yun Liang}
\newcommand{\GradusAuthorBlock}{%
  \IEEEauthorblockN{\GradusAuthorNames}
  \IEEEauthorblockA{Peking University\\
    \texttt{\{\href{mailto:nbli25@stu.pku.edu.cn}{nbli25},
      \href{mailto:xuyansong26@stu.pku.edu.cn}{xuyansong26}\}@stu.pku.edu.cn,
      \href{mailto:ericlyun@pku.edu.cn}{ericlyun@pku.edu.cn}}}}
\hypersetup{
  pdftitle={Gradus: Reaching Hard-to-Hit Functional Coverage Targets via Contract-Guided Waypoints},
  pdfauthor={\GradusAuthorNames},
  pdfsubject={},
  pdfkeywords={}
}

\begin{document}
\bstctlcite{IEEEexample:BSTcontrol}

\title{Gradus: Reaching Hard-to-Hit Functional Coverage Targets via Contract-Guided Waypoints}

\author{\GradusAuthorBlock}

\maketitle

\begin{abstract}
Functional coverage closure in register-transfer-level (RTL) verification is often bottlenecked by a long tail of hard-to-hit cross-coverage targets. Reaching these targets requires coupled configuration states, sequential prerequisites, and cycle-accurate events to line up at one sampling event. Simulation and fuzzing rarely align such tightly constrained combinations, whereas bounded model checking (BMC) suffers from state-space explosion at deep sequential bounds.

We present \textsc{Gradus}, a semi-formal large language model (LLM) agent framework that closes hard-to-hit functional coverage targets via contract-guided waypoints. From statically sliced RTL context, \textsc{Gradus} formulates lightweight agentic contracts to detect and resolve waypoint orderings that conflict with RTL guards, realizing segments via simulation while solving tight transitions with localized BMC. By extracting verified transitions into a persistent Kernel Memory with counterexample-guided refinement, \textsc{Gradus} reuses valid stimulus fragments across coupled targets and amortizes verification effort. \textsc{Gradus} closes an average of 94.4\% of RISC-V processor targets and 92.1\% of IP targets while reducing token usage and runtime by up to 48.5\% and 40.9\% relative to state-of-the-art agentic baselines.
\end{abstract}

\begin{IEEEkeywords}
electronic design automation, functional verification, large language models
\end{IEEEkeywords}
\section{Introduction}
\label{sec:introduction}

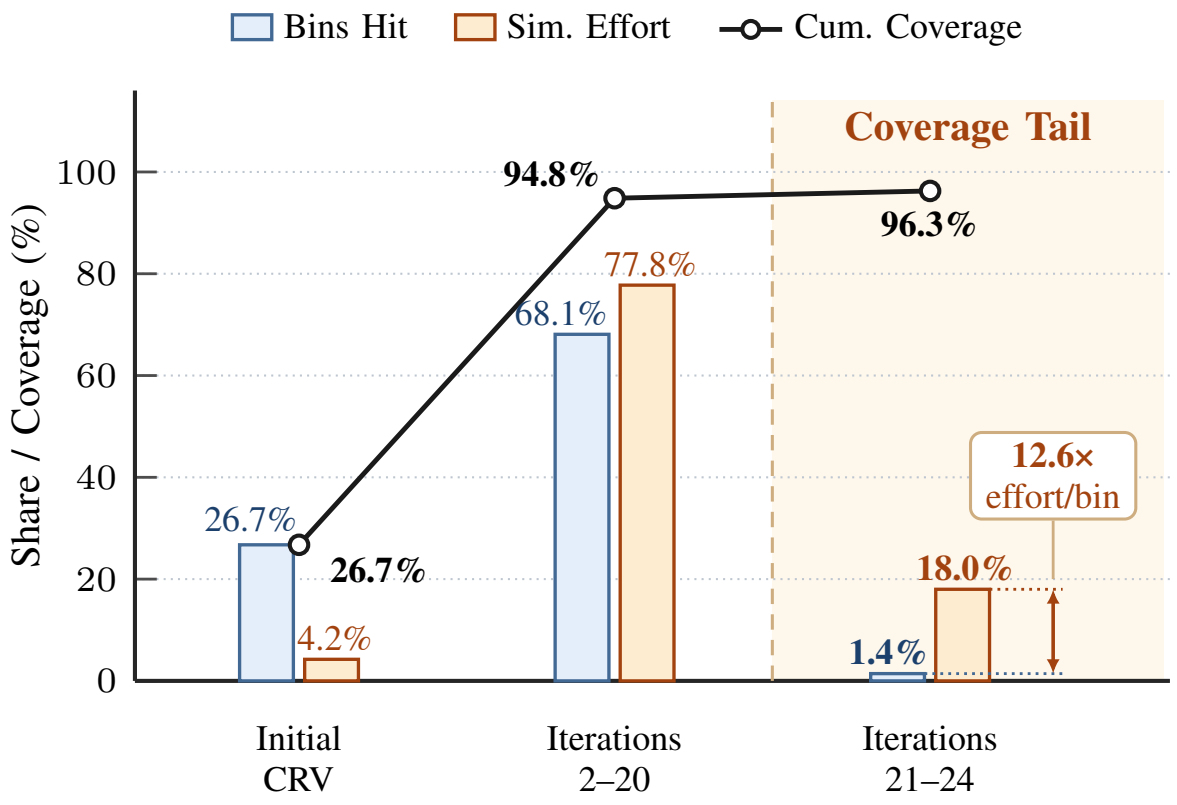
\begin{figure}[!htbp]
  \centering
  \resizebox{\columnwidth}{!}{% Figure 1 is included in the Introduction at column width.
\begingroup
\fontfamily{ptm}\selectfont
% Fill and accent colors from the framework and contract figures.
\definecolor{memfill}{RGB}{228,238,250}
\definecolor{agentfill}{RGB}{253,236,208}
\definecolor{pbadgedraw}{RGB}{66,104,148}
\definecolor{pbadgetext}{RGB}{28,64,108}
\definecolor{wborder}{RGB}{206,174,128}
\definecolor{codevar}{RGB}{162,66,14}
\definecolor{subborder}{RGB}{190,198,208}
\pgfplotsset{
  bar swatch/.style={legend image code/.code={
    \draw[##1] (0cm,-0.07cm) rectangle (0.27cm,0.10cm);}},
  coverage swatch/.style={legend image code/.code={
    \draw[coverage line] (0,0) -- (0.43cm,0);
    \draw[coverage mark] (0.215cm,0) circle[radius=1.65pt];}},
}
\begin{tikzpicture}[
  value label/.style={font=\scriptsize,anchor=south,inner sep=1.2pt},
  coverage label/.style={font=\scriptsize\bfseries,inner sep=1pt},
  coverage line/.style={draw=black!90,line width=0.95pt},
  coverage mark/.style={fill=white,draw=black!90,line width=0.8pt},
]
\begin{axis}[
  width=7.10cm, height=4.05cm, scale only axis,
  xmin=-0.52, xmax=2.76, ymin=0, ymax=116,
  axis x line*=bottom, axis y line*=left,
  ybar=2.2pt, bar width=10.5pt,
  xtick={0,1,2},
  xticklabels={{Initial\\CRV},{Iterations\\2--20},{Iterations\\21--24}},
  xticklabel style={font=\scriptsize,align=center,yshift=-0.2ex},
  x tick style={draw=none},
  ylabel={Share / Coverage (\%)},
  ylabel style={font=\footnotesize,yshift=-1.2ex},
  ytick={0,20,40,60,80,100},
  yticklabel style={font=\scriptsize},
  axis line style={draw=black!85,line width=0.8pt},
  tick style={draw=black!70,line width=0.55pt},
  ymajorgrids=true, xmajorgrids=false,
  grid style={draw=subborder,densely dotted,line width=0.4pt},
  legend style={font=\scriptsize,draw=none,fill=none,
    at={(0.48,1.04)},anchor=south,legend columns=3,
    /tikz/every even column/.append style={column sep=7pt}},
  legend cell align=left, clip=false,
  bar swatch,
]
\begin{scope}[on background layer]
  \fill[agentfill!40!white] (axis cs:1.50,0) rectangle (axis cs:2.74,114);
\end{scope}
\draw[wborder,densely dashed,line width=0.6pt]
  (axis cs:1.50,0) -- (axis cs:1.50,114);
\node[font=\footnotesize\bfseries,text=codevar,anchor=north,inner sep=1pt]
  at (axis cs:2.12,113) {Coverage Tail};

\addplot[fill=memfill,draw=pbadgedraw,line width=0.65pt]
  coordinates {(0,26.74) (1,68.10) (2,1.43)};
\addlegendentry{Bins Hit}
\addplot[fill=agentfill,draw=codevar,line width=0.65pt]
  coordinates {(0,4.24) (1,77.76) (2,18.00)};
\addlegendentry{Sim.\ Effort}
\addplot[sharp plot,coverage line,mark=*,mark size=1.8pt,
  mark options={coverage mark},forget plot]
  coordinates {(0,26.74) (1,94.84) (2,96.27)};
\addlegendimage{coverage swatch}
\addlegendentry{Cum.\ Coverage}

\node[value label,text=pbadgetext,anchor=south east]
  at ([xshift=1pt,yshift=1pt]axis cs:0,27.0) {26.7\%};
\node[value label,text=codevar]
  at ([xshift=7pt]axis cs:0,4.5) {4.2\%};
\node[value label,text=pbadgetext,anchor=south east]
  at (axis cs:1,68.4) {68.1\%};
\node[value label,text=codevar]
  at ([xshift=7pt]axis cs:1,78.1) {77.8\%};
\node[value label,text=pbadgetext,font=\scriptsize\bfseries]
  at ([xshift=-8pt]axis cs:2,1.8) {1.4\%};
\node[value label,text=codevar,font=\scriptsize\bfseries]
  at ([xshift=7pt]axis cs:2,18.4) {18.0\%};
\node[coverage label,anchor=north west]
  at (axis cs:0.08,25.5) {26.7\%};
\node[coverage label,anchor=south east]
  at (axis cs:0.98,96.0) {94.8\%};
\node[coverage label,anchor=north]
  at (axis cs:2.00,93.5) {96.3\%};

\draw[pbadgedraw,densely dotted,line width=0.55pt]
  ([xshift=-1.1pt]axis cs:2,1.43) -- (axis cs:2.42,1.43);
\draw[codevar,densely dotted,line width=0.55pt]
  ([xshift=11.6pt]axis cs:2,18.00) -- (axis cs:2.42,18.00);
\draw[codevar,line width=0.7pt,
  {Latex[length=2.8pt,width=2.6pt]}-{Latex[length=2.8pt,width=2.6pt]}]
  (axis cs:2.39,1.43) -- (axis cs:2.39,18.00);
\node[font=\scriptsize,text=codevar,fill=white,draw=wborder,
  line width=0.6pt,rounded corners=2.2pt,inner xsep=3pt,inner ysep=2pt,
  align=center,anchor=south] (effort) at (axis cs:2.39,31.5)
  {\textbf{12.6\texttimes}\\effort/bin};
\draw[wborder,line width=0.55pt] (effort.south) -- (axis cs:2.39,20.0);
\end{axis}
\end{tikzpicture}
\endgroup}
  \caption{Coverage vs.\ simulation effort in constrained-random verification of an industrial SoC interconnect (120k bins, 41.2k CPU-hours; redrawn from~\cite{kwon_dvcon}).}
  \label{fig:tail}
\end{figure}

Before a hardware design reaches fabrication, functional verification checks whether its register-transfer-level (RTL) implementation behaves as specified. In simulation-based verification, progress is tracked through functional coverage, which records observed design scenarios~\cite{systemverilog}. Coverage typically grows rapidly at first, as randomized stimuli readily exercise common behaviors, but soon flattens into a long tail of hard-to-hit coverage targets. Because reaching these remaining targets requires rare combinations of architectural states and multi-cycle event sequences, the final stage of coverage closure remains a major bottleneck~\cite{kwon_dvcon}. Fig.~\ref{fig:tail} illustrates this imbalance between coverage gain and simulation effort.

Existing verification paradigms struggle to close these remaining targets efficiently. Static formal methods, such as bounded model checking (BMC) and symbolic execution~\cite{mc,symexec}, reason over exact reachability conditions but suffer from state-space explosion at deep sequential bounds. Dynamic methods, including constrained-random verification (CRV)~\cite{crv,riscvdv} and fuzzing~\cite{rfuzz,difuzzrtl,thehuzz,cascade}, rely on randomized exploration whose hit probability drops sharply for tightly constrained state combinations. Semi-formal hybrid methods combine formal search with simulation~\cite{hypfuzz,bmcfuzz}, yet mainly target structural metrics rather than industrial functional covergroups. Meanwhile, recent large language model (LLM) agents~\cite{llm4dv,uvm2,haven,flame} rely heavily on iterative trial-and-error over coverage feedback, incurring high overhead on deep, coupled targets.

This difficulty stems from the structure of hard-to-hit cross-coverage targets, where multiple coverpoint conditions must hold simultaneously at a single sampling event~\cite{systemverilog}. Because a cross enumerates the Cartesian product of its coverpoints' bins—often coupling persistent configuration states, sequential prerequisites, and transient cycle-level events—only a tiny fraction of traces satisfy them. This sequential structure naturally motivates decomposing deep targets into intermediate \emph{waypoints}. Agbaria et al.~\cite{waypoints} chain shallow searches across waypoints to reach deep states incrementally. However, their approach requires engineers to specify waypoints manually, and samples diverse witnesses purely over assignments in the Boolean solution space while ignoring RTL semantic relationships.

To address these limitations, this paper presents \textsc{Gradus}, a semi-formal LLM agent framework for closing hard-to-hit functional coverage targets. Given an uncovered target, \textsc{Gradus} inspects the RTL code to extract explicit contracts—capturing preconditions, postconditions, and state-preservation constraints—and uses them to order waypoints while filtering out sequences that conflict with RTL guards. To traverse these waypoints reliably, the agent drives segments via simulation while selectively invoking BMC on intricate transitions where standalone LLMs suffer from hallucination and bit-level imprecision; because waypoints partition a deep reachability path into short segments, formal solving time is drastically reduced. Moreover, because cross-coverage takes combinations over shared constituent coverpoints, uncovered cross bins exhibit strong locality. \textsc{Gradus} distills verified waypoint transitions and their contracts into reusable \emph{kernels} stored in a persistent Kernel Memory, enabling direct reuse across related targets in the same design and amortizing verification cost.

Our main contributions are:
\begin{itemize}
  \item We design \textsc{Gradus}, a unified semi-formal agent framework that integrates static RTL slicing, waypoint planning, hybrid segment realization, and design-specific memory for functional coverage closure.
  \item We introduce a lightweight agentic contract model that couples RTL signal predicates with design-grounded prose to improve agent efficiency.
  \item We propose a persistent Kernel Memory with refinement rules to synthesize, maintain, and reuse verified stimulus fragments across coupled targets.
\end{itemize}

We evaluate \textsc{Gradus} on hard-to-hit cross-coverage targets across three RISC-V processors~\cite{ibex,wally,cva6} and 11 IP cores~\cite{opentitan,caliptra,adams_bridge}. \textsc{Gradus} closes an average of 94.4\% of processor targets and 92.1\% of IP targets while reducing LLM token usage and runtime by up to 48.5\% and 40.9\% relative to state-of-the-art agentic baselines.

\section{Background}
\label{sec:background}

\subsection{Functional Coverage} \label{sec:bg-coverage}

\begin{figure}[t]
  \centering
  \includegraphics[width=\columnwidth]{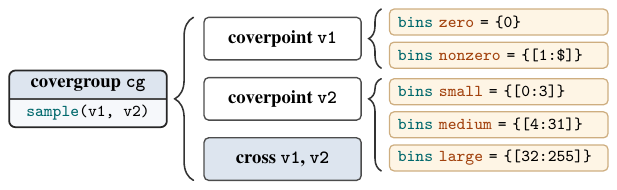}
  \caption{Hierarchical coverage definition: covergroups organize coverpoints and crosses, where cross hits require concurrent bin matching.}
  \label{fig:coverage-hierarchy}
\end{figure}

Functional coverage tracks verification progress through hierarchical structures defined in SystemVerilog covergroups~\cite{systemverilog}. As shown in Fig.~\ref{fig:coverage-hierarchy}, a covergroup bundles individual \emph{coverpoints} that monitor signal expressions by partitioning their value space into discrete \emph{bins}. To validate complex joint behaviors, designers use \emph{crosses} to form the Cartesian product of multiple coverpoints, where a cross bin is marked hit only when all constituent coverpoints match their target bins simultaneously.

\subsection{Semi-Formal Verification}
\label{sec:bg-semiformal}

Dynamic simulation executes concrete stimuli at high speed across full designs, whereas formal methods symbolically solve exact reachability conditions within a bounded cycle window. Semi-formal verification combines both paradigms by interleaving concrete simulation runs with localized formal searches~\cite{waypoints,hypfuzz,bmcfuzz}. Simulation advances the design while recording concrete register states as \emph{checkpoints}, from which a model checker unrolls the RTL transition relation over a short horizon to solve tightly constrained transitions. Conversely, formal \emph{witnesses} are replayed in simulation to confirm validity and continue exploration~\cite{hypfuzz,bmcfuzz}.

% Queue the two-column overview on page 2 so it can appear atop page 3.
\begin{figure*}[!t]
  \centering
  \includegraphics[width=\textwidth]{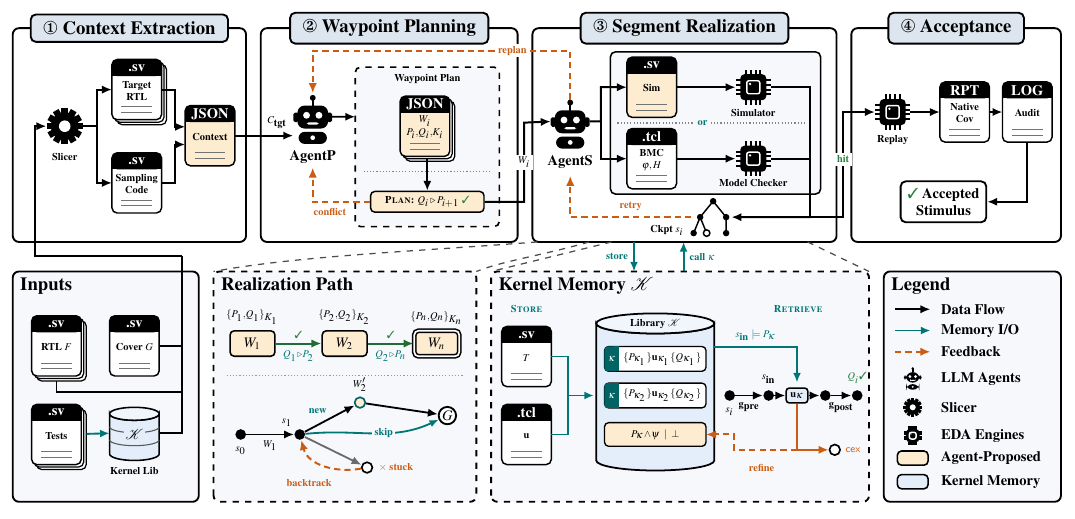}
  \caption{Overview of the \textsc{Gradus} framework. Given RTL code, an uncovered target $G$, existing tests, and persistent Kernel Memory $\mathcal{K}$, \textsc{Gradus} orchestrates two specialized LLM agents (\texttt{AgentP} for planning and \texttt{AgentS} for realization), static RTL slicing, and EDA engines across four stages: \ding{172} Context Extraction, \ding{173} Waypoint Planning, \ding{174} Segment Realization, and \ding{175} Acceptance.}
  \label{fig:overview}
\end{figure*}

\section{Formulation and Contract Model}
\label{sec:formulation}
\providecommand{\sem}[1]{[\![#1]\!]}
% =============================================================================

\subsection{Coverage Targets, Waypoints, and Kernels}
\label{sec:targets-waypoints}

An RTL design is modeled as a synchronous transition system with register state $s$, inputs $u$, and next-state function $F$:
\begin{equation}
  s_{t+1} = F(s_t, u_t), \qquad s_0 \in \mathcal{S}_0,
\end{equation}
where $t$ is the clock cycle and $\mathcal{S}_0$ is the initial state set.

A coverage target is represented by a predicate
\begin{equation}
  G(s, u) = \sigma(s, u) \land B(s, u),
\end{equation}
where $\sigma$ captures the sampling and enable conditions, and $B$ specifies the selected bin. For a cross bin, all participating bin conditions must hold at the same sample.

A \emph{waypoint} is a state predicate $W_i(s)$ specifying an intermediate condition toward $G$, with $W_n(s) = G(s, u)$ for a given sampling input $u$.

A kernel $\kappa$ acts as a witness for a verified transition. For a target predicate $\varphi$, $\kappa$ witnesses that $\varphi$ is reachable within a local horizon $H$:
\begin{equation}
  \exists k \le H,\, \mathbf{u}_\kappa:\;
  \bigwedge_{t=0}^{k-1} E(s_t, u_t) \;\land\; \varphi(s_k),
  \label{eq:kernel-witness}
\end{equation}
where $\mathbf{u}_\kappa = (u_0, \dots, u_{k-1})$ is the stimulus sequence (corresponding to an instruction sequence on processors or a transaction sequence on IP cores), $E$ denotes legal input constraints, and $\tau(s_0, \mathbf{u}_\kappa) = (s_0, \dots, s_k)$ is the trace induced by $F$.

\subsection{Contract Semantics}
\label{sec:contract-semantics}

Inspired by Hoare-style precondition/postcondition reasoning~\cite{hoare}, we pair each stimulus sequence $\mathbf{u} = (u_0, \dots, u_{L-1})$ with a contract $\mathcal{C} = (P, Q, K)$, written $\{P\}\,\mathbf{u}\,\{Q\}_K$. Over the induced trace $\tau(s_0, \mathbf{u}) = (s_0, \dots, s_L)$, satisfaction is defined as
\begin{equation}
  \tau \models \{P\}\,\mathbf{u}\,\{Q\}_K
  \iff P(s_0) \land Q(s_0, s_L) \land K(s_0) \land K(s_L),
  \label{eq:hoare}
\end{equation}
where $P$ specifies entry conditions and available resources; $Q(s_0, s_L)$ captures primary progress and side effects; and $K$ ($\mathtt{Keep}$) specifies conditions on state elements that must hold at both entry and exit ($s_0$ and $s_L$), such as established configurations or operating modes.

\subsection{Waypoint Contracts}
\label{sec:waypoint-contracts}

Each planned waypoint $W_i$ is governed by a waypoint contract $\{P_i\}\ \mathbf{u}_{W_i}\ \{Q_i\}_{K_i}$ over $\mathbf{u}_{W_i} = (u_0, \dots, u_{L-1})$:
\begin{equation}
  \bigwedge_{t=0}^{L-1} E(s_t, u_t) \;\land\; W_i(s_L), \quad \tau(s_0, \mathbf{u}_{W_i}) = (s_0, \dots, s_L).
  \label{eq:waypoint-stim}
\end{equation}
During planning, \textsc{Gradus} chains adjacent segments only when the postcondition and side effects of segment $i$ keep the next entry condition achievable:
\begin{equation}
  \mbox{\small $\textsc{Plan}\;
  \dfrac{\{P_i\}\,\mathbf{u}_{W_i}\,\{Q_i\}_{K_i} \; \{P_{i+1}\}\,\mathbf{u}_{W_{i+1}}\,\{Q_{i+1}\}_{K_{i+1}} \; Q_i \triangleright P_{i+1}}
        {\{P_i\}\,\mathbf{u}_{W_i}\,\{Q_i\}_{K_i} \;\triangleright\; \{P_{i+1}\}\,\mathbf{u}_{W_{i+1}}\,\{Q_{i+1}\}_{K_{i+1}}}$},
  \label{eq:waypoint-plan}
\end{equation}
where $Q_i \triangleright P_{i+1}$ means $Q_i$ leaves $P_{i+1}$ reachable, pruning orderings that conflict with RTL guards.

\subsection{Kernel Contracts}
\label{sec:kernel-contracts}

Unlike waypoint contracts, kernel contracts omit $\mathtt{Keep}$.

\textbf{Invocation.}
At a checkpoint satisfying $P_i$, \textsc{Gradus} invokes $\kappa \in \mathcal{K}$ to establish $Q_i$ by wrapping $\mathbf{u}_\kappa$ with simulation glue $\mathbf{g}_{\text{pre}}, \mathbf{g}_{\text{post}}$ for entry preparation and post-call settlement:
\begin{equation}
  \mbox{\small $\textsc{Call}\;
  \dfrac{\{P_i\}\,\mathbf{g}_{\text{pre}}\,\{P_\kappa\} \; \{P_\kappa\}\,\mathbf{u}_\kappa\,\{Q_\kappa\} \; \{Q_\kappa(s_{\text{in}},\cdot)\}\,\mathbf{g}_{\text{post}}\,\{Q_i\}}
        {\{P_i\}\ \mathbf{g}_{\text{pre}};\mathbf{u}_\kappa;\mathbf{g}_{\text{post}}\ \{Q_i\}}$},
  \label{eq:kernel-call}
\end{equation}
where $s_{\text{in}}$ is the entry state of $\mathbf{u}_\kappa$ and $\cdot$ binds its exit state $s_{\text{out}}$ upon starting $\mathbf{g}_{\text{post}}$. Satisfying only part of $Q_\kappa$ does not count as kernel success, and kernel success alone does not imply waypoint completion or native coverage closure of $G$.

\textbf{Extraction.}
Let $\{P\}\,\mathbf{u}\,\{Q\}$ abbreviate $\{P_\kappa\}\,\mathbf{u}_\kappa\,\{Q_\kappa\}$, and let $\sem{\cdot}_O \in \{\mathsf{T}, \mathsf{F}, \mathsf{U}\}$ denote three-valued evaluation over probed signals $O$. From $\tau = \tau(s_0, \mathbf{u})$, \textsc{Gradus} extracts $(P, Q)$ by abstracting predicates over $O$ that hold definitely along $\tau$:
\begin{equation}
  \tau \models \{P\}\,\mathbf{u}\,\{Q\}
  \iff \sem{P(s_0)}_O = \mathsf{T} \;\land\; \sem{Q(s_0, s_L)}_O = \mathsf{T}.
  \label{eq:kernel-extract}
\end{equation}
Since a concrete trace $\tau$ witnesses $\{P\}\,\mathbf{u}\,\{Q\}$ from a single $s_0$ rather than all states satisfying $P$, extracted contracts may be under-specified and require refinement.

\textbf{Refinement rules.}
Refinement uses only the kernel trace $\tau_\kappa = (s_0, \dots, s_L)$ (from $s_{\text{in}}$ after pre-glue to $s_{\text{out}}$ before post-glue).
Let $\mathsf{cex}(\tau_\kappa) \triangleq (\sem{P(s_0)}_O = \mathsf{T} \land \sem{Q(s_0, s_L)}_O = \mathsf{F})$; the refinement rules are:
\begin{equation}
\mbox{\small $\begin{aligned}
&\textsc{Retain}\;
  \dfrac{\sem{P(s_0)}_O = \mathsf{F} \;\lor\; \mathsf{U} \in \{\sem{P(s_0)}_O,\, \sem{Q(s_0, s_L)}_O\}}
        {\{P\}\,\mathbf{u}\,\{Q\} \;\leadsto\; \{P\}\,\mathbf{u}\,\{Q\}}
\\[8pt]
&\textsc{Tighten}\;
  \dfrac{\mathsf{cex}(\tau_\kappa) \;\; \sem{\psi(s_0)}_O = \mathsf{F} \;\; \tau'_\kappa \models \{P \land \psi\}\,\mathbf{u}\,\{Q\}}
        {\{P\}\,\mathbf{u}\,\{Q\} \;\leadsto\; \{P \land \psi\}\,\mathbf{u}\,\{Q\}}
\\[8pt]
&\textsc{Amend}\;
  \dfrac{\mathsf{cex}(\tau_\kappa) \quad \tau'_\kappa \models \{P\}\,\mathbf{u}'\,\{Q'\}}
        {\{P\}\,\mathbf{u}\,\{Q\} \;\leadsto\; \{P\}\,\mathbf{u}'\,\{Q'\}}
\\[8pt]
&\textsc{Deact}\;
  \dfrac{\mathsf{cex}(\tau_\kappa)}
        {\{P\}\,\mathbf{u}\,\{Q\} \;\leadsto\; \bot}
\end{aligned}$}
\label{eq:refine-rules}
\end{equation}
Under \textsc{Retain}, an unmet entry condition ($\mathsf{F}$, skipping the call) or incomplete observation ($\mathsf{U}$, adding signal probes) leaves the contract unrefuted. Upon $\mathsf{cex}(\tau_\kappa)$, the agent applies \textsc{Tighten} (conjoining a missing RTL guard $\psi$ to $P$) or \textsc{Amend} (updating $Q$ or $\mathbf{u}$), both gated on simulation re-verification $\tau'_\kappa$; otherwise, \textsc{Deact} marks the contract inactive ($\bot$).

\section{Overview}
\label{sec:overview}
% =============================================================================

Aiming to close hard-to-hit coverage targets without solver blowup or blind trial-and-error, \textsc{Gradus} couples two task-specific LLM agents (\texttt{AgentP} for planning and \texttt{AgentS} for stimulus synthesis, equipped with tool-use skills and the contract rules of Section~\ref{sec:formulation}) with static RTL slicing, electronic design automation (EDA) engines, and a persistent Kernel Memory $\mathcal{K}$, as shown in Fig.~\ref{fig:overview}. It outputs a replay-verified stimulus sequence alongside native coverage and audit reports, and takes four standard inputs:
\begin{itemize}
  \item \textbf{RTL design ($F$):} RTL implementation of the design under test (DUT).
  \item \textbf{Coverage target ($G$):} uncovered target cross bin.
  \item \textbf{Regression tests:} existing verification tests serving as initial kernel sources.
  \item \textbf{Kernel Library ($\mathcal{K}$):} a design-specific library of reusable, contract-annotated stimulus fragments.
\end{itemize}

Starting from these inputs, \textsc{Gradus} executes a four-stage workflow:
\begin{itemize}
  \item \textbf{\ding{172} Context Extraction.} A static \emph{Slicer} extracts the relevant target RTL cone and coverage-sampling testbench code into a compact JSON context $C_{\text{tgt}}$.
  \item \textbf{\ding{173} Waypoint Planning.} From $C_{\text{tgt}}$, \texttt{AgentP} decomposes reachability into contract-annotated waypoints and checks adjacent contract compatibility ($Q_i \triangleright P_{i+1}$).
  \item \textbf{\ding{174} Segment Realization.} Guided by each waypoint, \texttt{AgentS} advances checkpoints through simulation, kernel reuse from $\mathcal{K}$, or localized BMC.
  \item \textbf{\ding{175} Acceptance.} Candidate stimulus sequences are validated to confirm native coverage closure.
\end{itemize}

\textbf{Persistent Kernel Memory.}
$\mathcal{K}$ persists across targets as an evolving library of verified nontrivial transitions.

\section{Methodology}
\label{sec:methodology}
\providecommand{\sem}[1]{[\![#1]\!]}
% =============================================================================

\begin{figure}[t]
  \centering
  \includegraphics[width=\columnwidth]{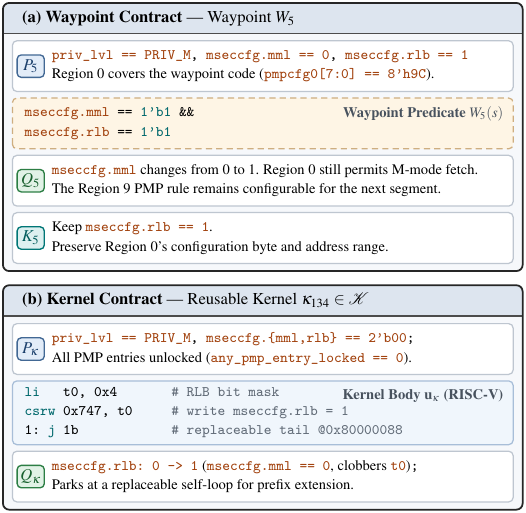}
  \caption{Agentic contract instances from Ibex: (a) a waypoint contract pairing a target state predicate $W_5(s)$ with $(P_5, Q_5, K_5)$, and (b) a reusable kernel contract in $\mathcal{K}$ wrapping a concise assembly fragment $\mathbf{u}_\kappa$ with $(P_\kappa, Q_\kappa)$.}
  \label{fig:agentic-contract}
\end{figure}

\subsection{Agentic Contract}
\label{sec:agentic-contract}

Requiring strictly compilable formal expressions is brittle, as LLMs often miswrite signal hierarchies or cycle-accurate syntax over complex RTL. Instead, \textsc{Gradus} represents contracts in a lightweight, semi-structured form that mixes observable RTL signal predicates with concise, design-grounded natural language (Fig.~\ref{fig:agentic-contract}; the example follows the Smepmp specification~\cite{smepmp}). Signal predicates check directly observable states, while prose captures architectural intent and side effects. In Fig.~\ref{fig:agentic-contract}, for instance, kernel $\kappa_{134}$ in (b) sets \texttt{mseccfg.rlb} from $0$ to $1$, establishing one of the entry conditions in $P_5$ of waypoint $W_5$ in (a).
Subsequently, to verify $Q_5$'s effect when realizing $W_5$, \texttt{AgentS} maps the Region~9 clause in $Q_5$ to the RTL guard for the next configuration write. Using probes relevant to this guard, \texttt{AgentS} reports $\mathsf{T}$ (permitted), $\mathsf{F}$ (blocked), or $\mathsf{U}$ if missing or unknown values prevent a decision.

\subsection{Kernel Library Initialization}
\label{sec:kernel-init}

Before closure, \textsc{Gradus} initializes the Kernel Library $\mathcal{K}$ from existing regression tests and templates. Guided by coverage semantics, an LLM agent first segments concrete stimulus sequences into distinct functional steps: for processors, it isolates multi-instruction sequences that establish key architectural states; for IP cores, it captures multi-cycle protocol handshakes and transaction sequences. Each fragment is simulated, and the agent extracts its contract $(P_\kappa, Q_\kappa)$ following Eqn.~\eqref{eq:kernel-extract} to seed $\mathcal{K}$ via $\mathsf{Store}$.

\subsection{Context Extraction}
\label{sec:context-extraction}

Following the data- and control-dependence principle of program slicing~\cite{slicing}, a deterministic static \emph{Slicer} starts from the signals referenced in the uncovered target predicate $G$ and backward-traces dependencies across module hierarchies to isolate the relevant RTL assignment and state-machine statements. Simultaneously, it extracts the corresponding covergroup definitions, sampling guards ($\sigma$), and interface monitor statements, packaging them into an initial context $C_{\text{tgt}}$.

\subsection{Contract-Guided Waypoint Planning}
\label{sec:waypoint-planning}

Whereas prior waypoint search takes an ordered sequence from the user~\cite{waypoints}, our planner derives the sequence from $C_{\text{tgt}}$. First, \texttt{AgentP} decomposes the target predicate $G$ into constituent architectural or protocol requirements and formulates an intermediate waypoint $W_i$ for each requirement. Then, based on the RTL logic relevant to each $W_i$, \texttt{AgentP} proposes $(P_i, Q_i, K_i)$ as candidate waypoint contracts $\{P_i\}\,\mathbf{u}_{W_i}\,\{Q_i\}_{K_i}$. Next, guided by the \textsc{Plan} rule (Eqn.~\eqref{eq:waypoint-plan}), \texttt{AgentP} cross-checks these contracts against the sliced RTL logic to detect ordering hazards, such as locking a configuration register before updating it. Finally, it topologically orders and refines the segments so that each postcondition preserves downstream feasibility ($Q_i \triangleright P_{i+1}$), resolving structural dead-ends before realization.

\subsection{Segment Realization}
\label{sec:segment-realization}

\begin{algorithm}[!t]
\caption{Contract-Guided Segment Realization}
\label{alg:realization}
\small\linespread{1.06}\selectfont
\algrenewcommand\algorithmicindent{1.0em}
\algnotext{EndIf}\algnotext{EndFor}\algnotext{EndWhile}
\begin{algorithmic}[1]
\Require Target $G$, context $C_{\text{tgt}}$, initial library $\mathcal{K}$
\Require Waypoint plan $\mathcal{W}=\langle\{P_i\}\,\mathbf{u}_{W_i}\,\{Q_i\}_{K_i}\rangle_{i=1}^n$
\Ensure Replay-verified stimulus sequence $\mathbf{u}_{\text{acc}}$, updated library $\mathcal{K}$
\State $i\gets0$,\; $s_0\in\mathcal{S}_0$,\; $\mathbf{u}_{\text{acc}}\gets\varepsilon$ \label{alg:realization-init}
\While{$\neg\mathsf{NativeOracle}(\mathbf{u}_{\text{acc}},G)$}
  \State $\{P_j\}\,\mathbf{u}_{W_j}\,\{Q_j\}_{K_j}\gets\texttt{AgentS}.\mathsf{Select}(\mathcal{W}_{>i},G,s_i)$ \label{alg:realization-select}
  \State $\mathbf{u}_{\text{seg}}\gets\bot$,\; $\kappa\gets\texttt{AgentS}.\mathsf{Retrieve}(\mathcal{K},s_i,Q_j)$ \label{alg:realization-reuse}
  \If{$\kappa\ne\bot$}
    \State $(\mathbf{g}_{\text{pre}},\mathbf{g}_{\text{post}})\gets\texttt{AgentS}.\mathsf{Glue}(s_i,\kappa)$ \label{alg:realization-glue}
    \State $\mathbf{u}\gets\mathbf{g}_{\text{pre}};\mathbf{u}_\kappa;\mathbf{g}_{\text{post}}$
    \State $\tau\gets\mathsf{Sim}(s_i,\mathbf{u})$
    \State $(\tau_{\text{pre}},\tau_\kappa,\tau_{\text{post}})\gets\tau$
    \State $s_{\text{in}}\gets\mathsf{end}(\tau_{\text{pre}})$,\; $s_{\text{out}}\gets\mathsf{start}(\tau_{\text{post}})$
    \State $p\gets\sem{P_\kappa(s_{\text{in}})}_O$,\; $q\gets\sem{Q_\kappa(s_{\text{in}},s_{\text{out}})}_O$
    \If{$p\!\land\!q\!=\!\mathsf{T}\land\texttt{AgentS}.\mathsf{Check}(\tau,\{P_j\}W_j\{Q_j\}_{K_j})$}
      \State $\mathbf{u}_{\text{seg}}\gets\mathbf{u}$
    \ElsIf{$p=\mathsf{F}\;\lor\;\mathsf{U}\in\{p,q\}$}
      \State $\texttt{AgentS}.\mathsf{Apply}(\text{\textsc{Retain}},\kappa)$ \label{alg:realization-retain}
    \ElsIf{$\mathsf{cex}(\tau_\kappa)$}
      \State $\texttt{AgentS}.\mathsf{Refine}(\mathcal{K},\kappa,\tau_\kappa)$ \Comment{Eqn.~\eqref{eq:refine-rules}} \label{alg:realization-refine}
    \EndIf
  \EndIf
  \For{$r\gets1$ \textbf{to} $R_{\max}+1$ \textbf{while} $\mathbf{u}_{\text{seg}}=\bot$} \label{alg:realization-sim}
    \If{$r\le R_{\max}$}
      \State $\mathbf{u}\gets\texttt{AgentS}.\mathsf{GenSim}(s_i,W_j,K_j)$
    \Else
      \State $(\varphi,H,E)\gets\mathsf{GenBMC}(s_i,W_j)$
      \State $\mathbf{u}\gets\mathsf{BMC}(s_i,\varphi,H,E,T_{\text{bmc}})$ \label{alg:realization-bmc-solve}
    \EndIf
    \If{$\mathbf{u}\ne\bot$}
      \State $\tau\gets\mathsf{Sim}(s_i,\mathbf{u})$
      \If{$\texttt{AgentS}.\mathsf{Check}(\tau,\{P_j\}\,W_j\,\{Q_j\}_{K_j})$} \label{alg:realization-keep}
        \State $\mathbf{u}_{\text{seg}}\gets\mathbf{u}$
        \If{$r>1$}
          \State $\texttt{AgentS}.\mathsf{Store}(\mathcal{K},\texttt{AgentS}.\mathsf{Extract}(\mathbf{u},\tau))$ \label{alg:realization-extract}
        \EndIf
      \EndIf
    \EndIf
  \EndFor
  \If{$\mathbf{u}_{\text{seg}}=\bot$}
    \If{$\texttt{AgentS}.\mathsf{NeedReplan}(s_i,\mathcal{W}_{>i})$} \label{alg:realization-replan}
      \State $\mathcal{W}_{>i}\gets\texttt{AgentP}.\mathsf{Replan}(C_{\text{tgt}},s_i,\mathcal{K})$
    \Else
      \State $(i,s_i,\mathbf{u}_{\text{acc}})\gets\texttt{AgentS}.\mathsf{Backtrack}(s_i,j)$ \label{alg:realization-backtrack-step}
    \EndIf
  \Else
    \State $\mathbf{u}_{\text{acc}}\gets\mathbf{u}_{\text{acc}};\mathbf{u}_{\text{seg}}$,\; $(i,s_i)\gets(j,\mathsf{end}(\tau))$ \label{alg:realization-extend}
    \State $\mathsf{SaveCheckpoint}(i,s_i,\mathbf{u}_{\text{acc}})$ \label{alg:realization-save}
  \EndIf
\EndWhile
\State \Return $\mathbf{u}_{\text{acc}},\mathcal{K}$
\end{algorithmic}
\end{algorithm}

Given a waypoint plan $\mathcal{W}$, Algorithm~\ref{alg:realization} treats $\mathcal{W}$ as a flexible guide rather than a rigid script. At each checkpoint, \texttt{AgentS} freely determines the realization path, skipping intermediate waypoints when downstream segments are directly reachable. Once simulation succeeds, \texttt{AgentS} checks from the trace $\tau$ whether it reaches the waypoint and satisfies the waypoint contract, saving a new checkpoint if so.

\textbf{Kernel reuse and refinement.} Guided by the current waypoint contract and \textsc{Call} (Eqn.~\eqref{eq:kernel-call}), \texttt{AgentS} selects the best-fitting kernel $\kappa$ from $\mathsf{Retrieve}$ and adds glue code $(\mathbf{g}_{\text{pre}}, \mathbf{g}_{\text{post}})$ as needed (Lines~\ref{alg:realization-select}--\ref{alg:realization-glue}). If simulation does not complete the segment, \texttt{AgentS} inspects the trace to update $\kappa$ per Eqn.~\eqref{eq:refine-rules} (Lines~\ref{alg:realization-retain}--\ref{alg:realization-refine}): it keeps $\kappa$ intact (adding probes if needed) under \textsc{Retain} when entry conditions are unmet or signals unprobed; patches overlooked prerequisites into the precondition under \textsc{Tighten}; adjusts the stimulus or postcondition under \textsc{Amend} (with both repairs re-verified in simulation); or disables $\kappa$ under \textsc{Deact} if repair fails.

\textbf{Simulation and formal fallback.} When no kernel resolves the segment, \texttt{AgentS} can either write stimulus sequences or invoke a formal tool. Since simulation-based testing iterates much faster, \texttt{AgentS} prioritizes direct simulation and uses exact solving only after repeated failures (Lines~\ref{alg:realization-sim}--\ref{alg:realization-extract}), combining simulation speed with formal precision in a semi-formal flow. If localized BMC returns no witness within its time budget $T_{\text{bmc}}$, \texttt{AgentS} either invokes $\texttt{AgentP}.\mathsf{Replan}$ or backtracks to an earlier checkpoint (Lines~\ref{alg:realization-replan}--\ref{alg:realization-backtrack-step}).

\subsection{Kernel Memory}
\label{sec:kernel-memory}

\textsc{Gradus} implements Kernel Memory $\mathcal{K}$ as a structured JSON key-value store. Alongside $\mathbf{u}_\kappa$ and $(P_\kappa, Q_\kappa)$, each entry carries a \texttt{type} key---a functional tag denoting the target hardware mechanism or design unit. $\mathsf{Retrieve}$ string-matches this \texttt{type} key to filter candidate kernels within the relevant category. In turn, $\mathsf{Store}$ first calls $\mathsf{Retrieve}$ on the matching \texttt{type} and tasks the agent with checking for semantic conflicts or duplication, inserting the new entry into $\mathcal{K}$ if none exists.

\subsection{Acceptance}
\label{sec:acceptance}

Candidate stimulus sequences $\mathbf{u}_{\text{acc}}$ are replayed end-to-end from reset in the native simulator. A sequence is accepted only if native coverage confirms an exact target bin hit and an execution audit verifies a complete, normal simulation exit with stimuli restricted to permitted interfaces.

\section{Evaluation}
\label{sec:evaluation}

We evaluate \textsc{Gradus} across 14 open-source processor and IP designs to answer four research questions:
\textbf{RQ1:} How many hard-to-hit coverage targets does each method close per trial on average?
\textbf{RQ2:} What are the token and runtime costs of \textsc{Gradus} during coverage closure?
\textbf{RQ3:} How much do contracts improve closure over pure waypoint search driven solely by simulation and BMC?
\textbf{RQ4:} How does enabling persistent Kernel Memory affect coverage closure and cost?

\subsection{Experimental Setup}
\label{sec:eval-setup}

\begin{table}[t]
\centering
\caption{Benchmark designs and coverage scopes.}
\label{tab:designs}
\footnotesize
\setlength{\tabcolsep}{4.8pt}
\begin{tabular}{@{}llcc@{}}
\toprule
Design & Category & Covergroups & Crosses \\
\midrule
Ibex~\cite{ibex}               & RV32 processor       &  3 &  13 \\
CORE-V Wally~\cite{wally}      & RV64 processor       & 19 & 178 \\
CVA6~\cite{cva6}               & RV64 processor       &  1 &   3 \\
IP cores~\cite{opentitan,caliptra,adams_bridge} & 11 IPs & 28 &  98 \\
\midrule
\textbf{Total}                 & \textbf{14 designs}  & \textbf{51} & \textbf{292} \\
\bottomrule
\end{tabular}
\end{table}

\textbf{Designs and targets.}
Table~\ref{tab:designs} lists our benchmarks using native functional coverage models: three RISC-V processors---32-bit in-order \emph{Ibex}~\cite{ibex}, 64-bit \emph{CORE-V Wally}~\cite{wally} (S-mode/Sv39), and 64-bit application-class \emph{CVA6}~\cite{cva6}---and 11 peripheral and security IP cores drawn from \emph{OpenTitan}~\cite{opentitan}, \emph{Caliptra}~\cite{caliptra}, and \emph{Adams Bridge}~\cite{adams_bridge}.\footnote{OpenTitan~\cite{opentitan}: \texttt{AES}, \texttt{CSRNG}, \texttt{ENTROPY\_SRC}, \texttt{HMAC}, \texttt{I2C}, \texttt{OTP\_CTRL}, \texttt{SPI\_DEVICE}, and \texttt{USBDEV}; Caliptra~\cite{caliptra}: \texttt{ECC} and \texttt{SOC\_IFC}; Adams Bridge~\cite{adams_bridge}: \texttt{ABR}.} From bins left unhit by existing regression suites, we retain reachable cross bins where standalone JasperGold~\cite{jaspergold} BMC times out (\texttt{undetermined}) within 30\,min on processors and 1\,h on IPs (given their larger search spaces).

\textbf{Baselines.}
On processors, we compare \textsc{Gradus} against \emph{BMCFuzz}~\cite{bmcfuzz} (semi-formal fuzzing) and \emph{FLAME}~\cite{flame} (an LLM agent). On IP cores, we compare against \emph{UVM$^2$}~\cite{uvm2} and \emph{HAVEN}~\cite{haven}, two agentic functional verification frameworks.

\textbf{Settings.}
All experiments use Synopsys VCS T-2022.06~\cite{vcs} for RTL simulation and native coverage replay, Cadence JasperGold~\cite{jaspergold} for BMC, and \texttt{deepseek-v4-1-flash-261017} as the LLM backbone across \textsc{Gradus} and all agentic baselines. In Algorithm~\ref{alg:realization}, we set $R_{\max} = 5$ and $T_{\text{bmc}} = 600$\,s.

\subsection{RQ1: Closing Hard-to-Hit Coverage Targets}
\label{sec:eval-rq1}

\begin{table}[!t]
\centering
\caption{Mean number of target cross bins closed per trial ($n=5$).}
\label{tab:rq1_closed}
\footnotesize
\setlength{\tabcolsep}{3.4pt}
\begin{tabular}{@{}lrrrr@{\hspace{7pt}}lr@{}}
\toprule
\multicolumn{5}{c}{RISC-V processors} & \multicolumn{2}{c}{IP cores} \\
\cmidrule(r){1-5}\cmidrule(l){6-7}
Method & Ibex & Wally & CVA6 & All & Method & All \\
Targets & 50 & 178 & 20 & 248 & Targets & 156 \\
\midrule
\textsc{Gradus} & 43.6 & 171.0 & 19.6 & 234.2 & \textsc{Gradus} & 143.6 \\
BMCFuzz~\cite{bmcfuzz} & 16.2 & 0.0 & 6.0 & 22.2 & UVM$^2$~\cite{uvm2} & 111.6 \\
FLAME~\cite{flame} & 23.2 & 170.0 & 19.4 & 212.6 & HAVEN~\cite{haven} & 105.0 \\
\bottomrule
\end{tabular}
\end{table}

Because the unhit cross bins are too numerous to evaluate exhaustively, we select $|\mathcal{T}| = 404$ targets by taking a representative subset of bins from each of the 292 crosses, weighting selection toward more deeply coupled and harder targets ($\mathcal{T}$ is a representative subset of similar bins per cross, not all hard-to-hit bins; the ablation targets are selected differently). Each method attempts every target in its group once per trial. We count a distinct bin when native coverage replay confirms a hit within 30\,min on processors or 1\,h on IPs. \textsc{Gradus} resets Kernel Memory ($\mathcal{K}_0=\emptyset$) for each target. Table~\ref{tab:rq1_closed} averages counts over five independent trials. The \emph{All} columns sum counts across designs within each trial.

\textsc{Gradus} closes 94.4\% of processor targets and 92.1\% of IP targets, outperforming all baselines. On Wally, the testbench's large mutable memory prevents BMCFuzz~\cite{bmcfuzz} from generating new states. Meanwhile, FLAME~\cite{flame}, UVM$^2$~\cite{uvm2}, and HAVEN~\cite{haven} task agents with writing stimulus sequences directly: coupled cross conditions are hard to satisfy in one shot without disrupting one another, and without formal tools, agents struggle to craft exact conditions.

\begin{table}[t]
    \centering
    \caption{Mean token usage and wall-clock runtime per target bin across all targets.}
    \label{tab:rq2_tokens}
    \footnotesize
    \setlength{\tabcolsep}{3pt}
    \begin{tabular}{@{}llrrrr@{}}
        \toprule
        & & \multicolumn{2}{c}{Tokens (k)} & \multicolumn{2}{c}{Runtime (s)} \\
        \cmidrule(lr){3-4}\cmidrule(l){5-6}
        Category & Method & Baseline & \textsc{Gradus} & Baseline & \textsc{Gradus} \\
        \midrule
        Processors & FLAME~\cite{flame} & 651 & 335 & 822.8 & 657.6 \\
        \midrule
        \multirow{2}{*}{IP cores} & UVM$^2$~\cite{uvm2} & 1999 & \multirow{2}{*}{1693} & 2104.4 & \multirow{2}{*}{1244.2} \\
        & HAVEN~\cite{haven} & 2175 & & 2095.5 & \\
        \bottomrule
    \end{tabular}
\end{table}

\subsection{RQ2: Token and Runtime Cost}
\label{sec:eval-rq2}

Table~\ref{tab:rq2_tokens} compares mean token usage and wall-clock runtime per target bin against agentic baselines on the trials in Section~\ref{sec:eval-rq1}.
On processors, \textsc{Gradus} uses 48.5\% fewer tokens and 20.1\% less runtime than FLAME~\cite{flame}; on IP cores, it uses 15.3\%/22.2\% fewer tokens and 40.9\%/40.6\% less runtime than UVM$^2$~\cite{uvm2}/HAVEN~\cite{haven}.
During realization, context carries forward and is shared across segments, reducing token usage and improving efficiency.

\begin{figure}[!t]
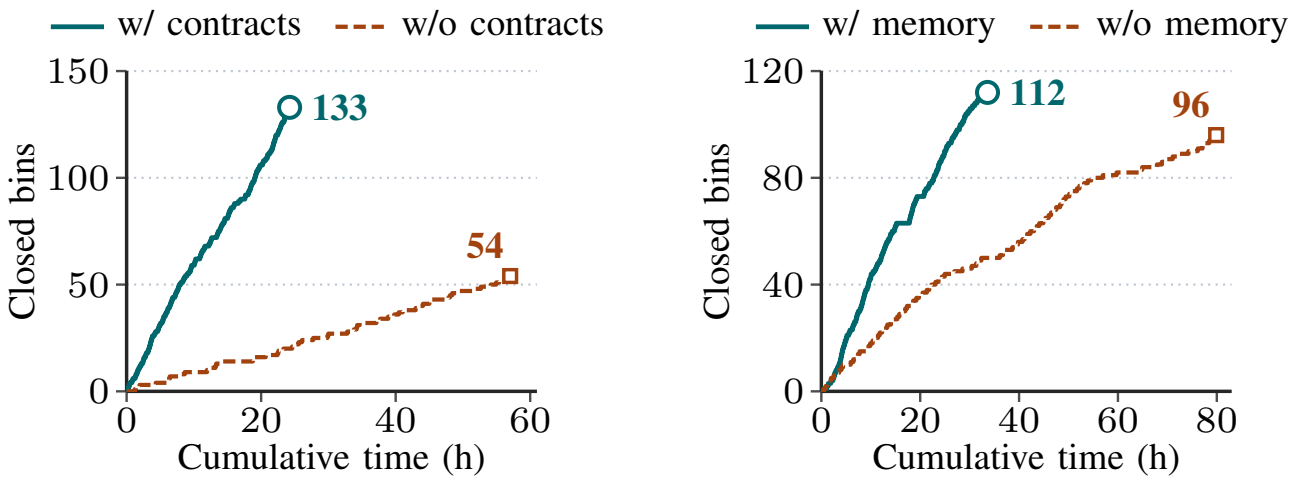

    \centering
    \begin{subfigure}[b]{0.485\columnwidth}
        \centering
        % Contract ablation on CORE-V Wally. Included at the subfigure's final width.
\begingroup
\fontfamily{ptm}\selectfont
\input{figs/ablation_axes}
\begin{tikzpicture}
\begin{axis}[ablation axis,
  xmin=0,xmax=61,ymin=0,ymax=150,
  xtick={0,20,40,60},ytick={0,50,100,150},
]
\addplot[draw=ablationteal,line width=0.9pt]
  table[x=gradus_h,y=gradus_bins]{figs/rq3_contract_curve.dat}
  coordinate[pos=1] (gradusEnd);
\addlegendentry{w/ contracts}
\addplot[draw=ablationrust,line width=0.8pt,dash pattern=on 2.3pt off 1.1pt]
  table[x=baseline_h,y=baseline_bins]{figs/rq3_contract_curve.dat}
  coordinate[pos=1] (baselineEnd);
\addlegendentry{w/o contracts}
% Mark and label the last observation of each series at its own elapsed time.
\node[circle,draw=ablationteal,fill=white,line width=0.75pt,inner sep=1.4pt]
  at (gradusEnd) {};
\node[anchor=west,font=\scriptsize\bfseries,text=ablationteal,inner sep=2pt]
  at ([xshift=2pt]gradusEnd) {133};
\node[rectangle,draw=ablationrust,fill=white,line width=0.65pt,inner sep=1.2pt]
  at (baselineEnd) {};
\node[anchor=south east,font=\scriptsize\bfseries,text=ablationrust,inner sep=1pt]
  at ([yshift=2.2pt]baselineEnd) {54};
\end{axis}
\end{tikzpicture}
\endgroup
        \caption{Impact of contracts}
        \label{fig:rq3_contract}
    \end{subfigure}
    \hfill
    \begin{subfigure}[b]{0.485\columnwidth}
        \centering
        % Persistent Kernel Memory ablation on OpenTitan USBDEV. Included at the subfigure's final width.
\begingroup
\fontfamily{ptm}\selectfont
\input{figs/ablation_axes}
\begin{tikzpicture}
\begin{axis}[ablation axis,
  xmin=0,xmax=83,ymin=0,ymax=120,
  xtick={0,20,40,60,80},ytick={0,40,80,120},
]
\addplot[draw=ablationteal,line width=0.9pt]
  table[x=memory_h,y=memory_bins]{figs/rq4_memory_curve.dat}
  coordinate[pos=1] (memoryEnd);
\addlegendentry{w/ memory}
\addplot[draw=ablationrust,line width=0.8pt,dash pattern=on 2.3pt off 1.1pt]
  table[x=cold_h,y=cold_bins]{figs/rq4_memory_curve.dat}
  coordinate[pos=1] (coldEnd);
\addlegendentry{w/o memory}
% Mark and label the last observation of each series at its own elapsed time.
\node[circle,draw=ablationteal,fill=white,line width=0.75pt,inner sep=1.4pt]
  at (memoryEnd) {};
\node[anchor=west,font=\scriptsize\bfseries,text=ablationteal,inner sep=2pt]
  at ([xshift=2pt]memoryEnd) {112};
\node[rectangle,draw=ablationrust,fill=white,line width=0.65pt,inner sep=1.2pt]
  at (coldEnd) {};
\node[anchor=south east,font=\scriptsize\bfseries,text=ablationrust,inner sep=1pt]
  at ([yshift=2.2pt]coldEnd) {96};
\end{axis}
\end{tikzpicture}
\endgroup
        \caption{Impact of Kernel Memory}
        \label{fig:rq4_memory}
    \end{subfigure}
    \caption{Cumulative hard cross bins closed on (a) CORE-V Wally with and without contracts ($\mathcal{K}_0 = \emptyset$) and (b) OpenTitan USBDEV with and without persistent Kernel Memory.}
    \label{fig:ablation_curves}
\end{figure}

\subsection{RQ3: Impact of Contracts}
\label{sec:eval-rq3}

Fig.~\ref{fig:ablation_curves}(a) compares \emph{w/ contracts} ($\mathcal{K}_0 = \emptyset$) with \emph{w/o contracts} (waypoints only) in identical target order on 138 virtual-memory-related hard cross bins from CORE-V Wally, chosen for having complex dependencies.
Compared with \emph{w/o contracts}, \emph{w/ contracts} closes 79 more bins in 57.5\% less cumulative time.
Without contracts, waypoint planning is more prone to ordering conflicts, and the agent cannot judiciously extract and apply kernels, incurring costly retries.

\subsection{RQ4: Impact of Kernel Memory}
\label{sec:eval-rq4}

Fig.~\ref{fig:ablation_curves}(b) compares \emph{w/ memory} (persistent Kernel Memory) with \emph{w/o memory} (resetting $\mathcal{K}_0 = \emptyset$ per bin) on all hard-to-hit bins in six selected OpenTitan USBDEV crosses (120 bins in total) in identical target order.
Compared with \emph{w/o memory}, \emph{w/ memory} closes 16 more bins in 57.9\% less cumulative time.
This gain comes from two levels of reuse: bins within a cross exhibit strong local similarity that enables extensive step reuse, while different crosses also share prerequisite steps when they involve common coverpoints.

\section{Conclusion}
\label{sec:conclusion}

This work presents \textsc{Gradus}, a semi-formal LLM agent framework that closes hard-to-hit functional coverage targets via contract-guided waypoints. \textsc{Gradus} extracts agentic contracts from RTL to guide efficient waypoint planning and segment realization, combines simulation-driven setup with localized BMC on tight transitions, and reuses verified steps across related targets via a persistent Kernel Memory. Across five trials, it efficiently closes an average of 93.5\% of the 404 hard-to-hit coverage targets.

% Preprint: references continue on the last body page instead of starting
% a references-only page, so the conclusion is not followed by blank space.
\bibliographystyle{IEEEtran}
\bibliography{references}

\end{document}